\documentclass[prl,aps,twocolumn,superscriptaddress,floatfix]{revtex4-2}

\usepackage[latin9]{inputenc}
\usepackage{amsmath}
\usepackage{amssymb}
\usepackage{graphicx}
\usepackage{esint}
\usepackage{times}
\usepackage{pifont}
\usepackage[unicode=true,
bookmarks=true,bookmarksnumbered=false,bookmarksopen=false,
breaklinks=false,pdfborder={0 0 1},backref=false,colorlinks=true]
{hyperref}
\hypersetup{
    linkcolor=magenta, urlcolor=blue, citecolor=blue, pdfstartview={FitH}, hyperfootnotes=false, unicode=true}

\makeatletter

\pdfpageheight\paperheight
\pdfpagewidth\paperwidth

\@ifundefined{textcolor}{}
{%
    \definecolor{BLACK}{gray}{0}
    \definecolor{WHITE}{gray}{1}
    \definecolor{RED}{rgb}{1,0,0}
    \definecolor{GREEN}{rgb}{0,1,0}
    \definecolor{BLUE}{rgb}{0,0,1}
    \definecolor{CYAN}{cmyk}{1,0,0,0}
    \definecolor{MAGENTA}{cmyk}{0,1,0,0}
    \definecolor{YELLOW}{cmyk}{0,0,1,0}
}

\usepackage{xcolor}
\usepackage{soul}

\definecolor{blue}{rgb}{0,0,1}
\definecolor{red}{rgb}{1,0,0}
\definecolor{green}{rgb}{0,1,0}

\makeatother

\begin{document}

\title{Experimental Demonstration of Control-Assisted Interleaved Randomized Benchmarking \\ in a Superconducting Circuit}

\author{De-Jian Pan} 
\thanks{These authors contributed equally to this work.}

\author{Yu Zhao}  
\thanks{These authors contributed equally to this work.}
\affiliation{Key Laboratory of Atomic and Subatomic Structure and Quantum Control (South China Normal University), Ministry of Education,\\
Guangdong Basic Research Center of Excellence for Structure and Fundamental Interactions of Matter,\\
and School of Physics, South China Normal University, Guangzhou 510006, China}

\author{Wei-Xin Zhang} 

\author{Yuan-Ke Zhu} 

\affiliation{Key Laboratory of Atomic and Subatomic Structure and Quantum Control (South China Normal University), Ministry of Education,\\
Guangdong Basic Research Center of Excellence for Structure and Fundamental Interactions of Matter,\\
and School of Physics, South China Normal University, Guangzhou 510006, China}

\author{Qing-Xian Lv} 
\affiliation{Key Laboratory of Atomic and Subatomic Structure and Quantum Control (South China Normal University), Ministry of Education,\\
Guangdong Basic Research Center of Excellence for Structure and Fundamental Interactions of Matter,\\
and School of Physics, South China Normal University, Guangzhou 510006, China}
\affiliation{Guangdong Provincial Key Laboratory of Quantum Engineering and Quantum Materials,\\
Guangdong-Hong Kong Joint Laboratory of Quantum Matter, and Frontier Research Institute for Physics,\\
South China Normal University, Guangzhou 510006, China}

\author{Ji Chu} 
\affiliation{International Quantum Academy, Shenzhen 518048, China}

\author{\\Hai-Feng Yu} 
\affiliation{Beijing Key Laboratory of Fault-Tolerant Quantum Computing, Beijing Academy of Quantum Information Sciences, Beijing 100193, China}
\affiliation{Hefei National Laboratory, Hefei 230088, China}

\author{Yang Yu} 
\affiliation{National Laboratory of Solid State Microstructures,
 School of Physics, Nanjing University, Nanjing 210093, China}
 \affiliation{Shishan Laboratory, Suzhou Campus of Nanjing University, Suzhou 215163, China}
\affiliation{Hefei National Laboratory, Hefei 230088, China}

\author{Zheng-Yuan Xue}
\email{zyxue83@163.com}
\affiliation{Key Laboratory of Atomic and Subatomic Structure and Quantum Control (South China Normal University), Ministry of Education,\\
Guangdong Basic Research Center of Excellence for Structure and Fundamental Interactions of Matter,\\
and School of Physics, South China Normal University, Guangzhou 510006, China}
\affiliation{Guangdong Provincial Key Laboratory of Quantum Engineering and Quantum Materials,\\
Guangdong-Hong Kong Joint Laboratory of Quantum Matter, and Frontier Research Institute for Physics,\\
South China Normal University, Guangzhou 510006, China}
\affiliation{Hefei National Laboratory, Hefei 230088, China}

\author{Hui Yan}
\email{yanhui@scnu.edu.cn}

\affiliation{Key Laboratory of Atomic and Subatomic Structure and Quantum Control (South China Normal University), Ministry of Education,\\
Guangdong Basic Research Center of Excellence for Structure and Fundamental Interactions of Matter,\\
and School of Physics, South China Normal University, Guangzhou 510006, China}
\affiliation{Guangdong Provincial Key Laboratory of Quantum Engineering and Quantum Materials,\\
Guangdong-Hong Kong Joint Laboratory of Quantum Matter, and Frontier Research Institute for Physics,\\
South China Normal University, Guangzhou 510006, China}
\affiliation{Hefei National Laboratory, Hefei 230088, China}

\author{Shi-Liang Zhu}
\email{slzhu@scnu.edu.cn}
\affiliation{Key Laboratory of Atomic and Subatomic Structure and Quantum Control (South China Normal University), Ministry of Education,\\
Guangdong Basic Research Center of Excellence for Structure and Fundamental Interactions of Matter,\\
and School of Physics, South China Normal University, Guangzhou 510006, China}
\affiliation{Guangdong Provincial Key Laboratory of Quantum Engineering and Quantum Materials,\\
Guangdong-Hong Kong Joint Laboratory of Quantum Matter, and Frontier Research Institute for Physics,\\
South China Normal University, Guangzhou 510006, China}
\affiliation{Hefei National Laboratory, Hefei 230088, China}
\affiliation{Quantum Science Center of Guangdong-Hong Kong-Macao Greater Bay Area, Shenzhen 518045, China}

\author{Sai Li}
\email{lisai@scnu.edu.cn}
\affiliation{Key Laboratory of Atomic and Subatomic Structure and Quantum Control (South China Normal University), Ministry of Education,\\
Guangdong Basic Research Center of Excellence for Structure and Fundamental Interactions of Matter,\\
and School of Physics, South China Normal University, Guangzhou 510006, China}
\affiliation{Guangdong Provincial Key Laboratory of Quantum Engineering and Quantum Materials,\\
Guangdong-Hong Kong Joint Laboratory of Quantum Matter, and Frontier Research Institute for Physics,\\
South China Normal University, Guangzhou 510006, China}

\date{\today}

\begin{abstract}

Quantum gates constitute the fundamental building blocks of quantum computing, with gate fidelity governing the performance and reliability of quantum processors.  Although standard interleaved randomized benchmarking is widely adopted to quantify gate fidelities, this standard protocol delivers trustworthy results solely for Clifford gates but cannot faithfully characterize non-Clifford operations. This constraint drastically limits its utility for benchmarking arbitrary quantum gates essential to quantum information processing. 
Here, we propose an efficient control-assisted interleaved randomized benchmarking method for characterizing arbitrary quantum gates and experimentally demonstrate its performance in a superconducting circuit.
We begin with benchmarking non-Clifford single-qubit gates to validate our protocol, where measured fidelities saturate near the decoherence limit of the device. 
Furthermore, we benchmark 
the two-qubit  controlled-Z gate, where we perform parallel measurements using our proposed and conventional protocols, obtaining consistent fidelity values. 
Finally, we confirm the generality of our control-assisted framework by characterizing universal single-qutrit gates. 
Therefore, our protocol offers a versatile benchmarking method for arbitrary quantum operations, laying an essential experimental foundation for the advancement of the near-term quantum information hardware.

\end{abstract}
\maketitle

Quantum information processing lies at the heart of modern quantum science and technology, with remarkable achievements in various subfields such as quantum simulation~\cite{Georgescu2014,tan2018,tan2019,Cai2019,Ji2020,tan2021,Daley2022}, quantum sensing~\cite{Giovannetti2006,Giovannetti2011,Degen2017,Barry2020}, quantum computing~\cite{Ekert1996,Tameem2018,Preskill2018}, etc. Fundamental to quantum information processing are quantum operations that act as elementary logical primitives for quantum-state manipulation. However, quantum operations on state-of-the-art quantum processors are inherently susceptible to noise, imposing severe constraints on their practical applications~\cite{Preskill2018}. 
Therefore, accurately quantifying the fidelity of quantum operations is of great significance for assessing the performance of a quantum processor, and extensive efforts have been dedicated to their precise characterization.
A direct method to reconstruct the complete dynamical behavior of quantum operations is quantum process tomography (QPT)~\cite{Nielsen2010}. When state-preparation and measurement (SPAM) errors exist, QPT estimation absorbs such errors and yields results inconsistent with the true underlying quantum dynamics. 
For most practical quantum information applications, partial noise characterization is sufficient, and full reconstruction data provided by QPT becomes unnecessary. This has spurred the development of various benchmarking protocols that quantify quantum operations through the average gate fidelity, which is independent of SPAM errors~\cite{Hashim2025}.

One simple and representative approach is  randomized benchmarking (RB)~\cite{Emerson2005,Knill2008,Magesan2011}, which estimates the average error over a full gate set, i.e., the full Clifford group~\cite{Magesan2011}, and has been demonstrated in diverse experimental implementations~\cite{Knill2008,Ryan2009,Chow2009,Chow2010,Olmschenk2010,Brown2011}. 
Subsequently, interleaved randomized benchmarking (IRB) has been proposed~\cite{Magesan2012} and widely demonstrated~\cite{Magesan2012,Kelly2014,barends2014,Xu2018,hu2019,Xu2020Geometric,Collodo2020,Xu2020,Morvan2021,noiri2022,Xie2023,Yu2025} to characterize individual Clifford gates. 
However, standard IRB fails to characterize individual non-Clifford gates, despite the fact that such gates are vital for universal quantum computing and streamline quantum algorithm hardware implementations~\cite{Khaneja2001,Bravyi2016,chong2017,Foxen2020}. In particular, high-fidelity non-Clifford gates are indispensable for fault-tolerant quantum computing, where
universality is achieved through magic-state distillation and the resource overhead is highly sensitive to the
error rate of the non-Clifford gates employed~\cite{Bravyi2005,Litinski2019,Campbell2017}. This limitation originates from three stringent prerequisites of standard RB. First, the benchmarking gate set must form a unitary 2-design, so that the noise twirled over the group reduces to a single-parameter depolarizing channel and the sequence fidelity exhibits a simple exponential decay. Second, it must be efficiently simulable on a classical computer, so that the final recovery gate inverting the whole sequence can be computed. Third, it must admit efficient compilation into native gates. The Clifford group, together with a few closely related groups, is essentially the only gate set satisfying all three requirements, whereas gate sets containing generic non-Clifford gates violate at least one of them. Later, IRB was extended to characterize certain non-Clifford gates within the CNOT-dihedral group~\cite{Harper2017,Garion2021}. Nevertheless, they are constrained by the fixed structure of the dihedral group, and thus carry inherent limitations. 
In addition, an effective Clifford unitary benchmarking scheme was proposed to characterize continuous families of gates~\cite{abrams2020}. However, it imposes heavy measurement overhead and fails to resolve the separate error sources of each gate within each pair of gates.
Moreover, cross-entropy benchmarking (XEB)~\cite{boixo2018,arute2019}, designed to evaluate multi-qubit gate fidelities, can also characterize arbitrary non-Clifford operations. But its reliable estimations are based on the assumption of spatially homogeneous and temporally uncorrelated weak noise ~\cite{Gao2024}. Furthermore, XEB exhibits statistical fluctuations substantially greater than that of RB protocols under identical sampling overhead.
Recently, mirror RB~\cite{Proctor2022NP,Proctor2022PRL,Hines2023} was proposed to enable scalable characterization of universal gate sets, yet it suffers from a systematic underestimation of the actual gate error rate. 
Thus, a simple and practical protocol capable of accurately benchmarking arbitrary quantum gates remains lacking.

In this Letter, we propose and experimentally demonstrate a control-assisted interleaved randomized
benchmarking (CIRB) protocol that lifts this restriction to arbitrary quantum gates. The main idea is to insert a
customized auxiliary control operation $\mathcal{A}$ immediately after the target gate 
$G$, such that the composite operation $\mathcal{A}G $ belongs to the Clifford group. 
This constructed Clifford gate restores the prerequisites of
standard RB, so that the composite error of the gate pair can be quantified with the standard IRB protocol.
Provided that the auxiliary gate is implemented by time-reversing the control of the target gate, the two gates
share nearly identical error channels, which allows the target-gate error to be resolved from the composite error.
We implement the CIRB protocol in a superconducting circuit and benchmark three classes of non-Clifford
gates: single-qubit gates whose extracted error rates saturate the  $T_1$ decoherence limit, a two-qubit controlled
phase gate yielding error rates consistent with conventional IRB, and universal single-qutrit gates, confirming
the generality of the control-assisted framework.

\begin{figure}[t]
\includegraphics{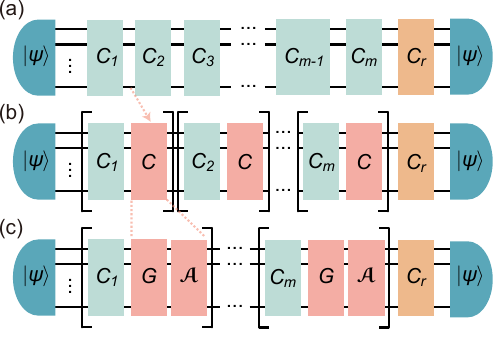}
\caption{Schematic illustration of CIRB protocol. (a-c) Schemes for the RB, IRB, and CIRB protocols. The target gate $G$ and ancillary quantum control gate $\mathcal{A}$ are successively interleaved with random Clifford gates $\mathcal{C}_i$ chosen from the Clifford group. A final gate $\mathcal{C}_r$ is performed to make the total sequence equal to the identity operation.}
\label{fig1}
\end{figure}

We first briefly review standard RB protocols~\cite{Magesan2011}, as illustrated in Fig.~\ref{fig1}(a), $N$ sequences of $m+1$ quantum operations are generated, where each of the first $m$ operations is randomly and uniformly selected from the Clifford group, and the final operation is determined by the inverse of the product  of the first $m$ operations to produce an overall identity operation. 
Assuming that each Clifford gate $\mathcal{C}_{n_k}$ has a gate-independent error channel $\Lambda_{n_k}$, the complete  sequence can be modeled as
\begin{eqnarray}
\label{EqRB}
\mathcal{S}_{\textbf{n}_\textbf{m}} = \bigcirc^{m+1}_{k=1}(\Lambda_{n_k}\circ\mathcal{C}_{n_k}),
\end{eqnarray}
where $\circ$ represents a composition, $\textbf{n}_\textbf{m}$ is the $m$-tuple $(n_1,...,n_m)$ and $n_{m+1}$ is determined by $\textbf{n}_\textbf{m}$.
Then,  the probability of each sequence with the same initial state $\rho_\psi$ and measurement $E_\psi$ can be written as  $\text{Tr}[E_\psi\mathcal{S}_{\textbf{n}_\textbf{m}}(\rho_\psi)]$, where $\rho_\psi$ and $E_\psi$ have taken into account the state-preparation and measurement errors, respectively. 
Averaging over all probabilities measured from the $N$ random sequences yields the sequence fidelity $F_\text{seq}(m,\psi)$, which can be fitted by the model $F_\text{seq}(m,\psi)=Ap^m+B$ for gate-independent errors. 
The coefficients $A$ and $B$ absorb the state preparation and measurement errors together with the imperfections of the final recovery gate, and the parameter $p$  is related to the average single-gate error rate $r$ via $r = (1-p)(d-1)/d$, with $d$ being the Hilbert-space dimension of the quantum system. 
For the gate-dependent error case, standard RB cannot reliably characterize gate quality, so we do not discuss it here. 

To benchmark a specific Clifford element $\mathcal{C}$,  the standard IRB~\cite{Magesan2012} with the sequence shown in Fig.~\ref{fig1}(b) is implemented. 
The deterministic Clifford element $\mathcal{C}$ is inserted behind each of the first $m$ random Clifford operations within  the standard RB sequence. 
The final operation is determined by the inverse of the product of the first $m$ random operations and the $m$ deterministic $\mathcal{C}$ operations to produce an overall identity operation.
Then, the total sequence is modeled as
\begin{eqnarray}
\label{EqIRB}
\mathcal{V}_{\textbf{n}_\textbf{m}} = \Lambda_{n_{m+1}}\circ\mathcal{C}_{n_{m+1}}\circ[\bigcirc^{m}_{k=1}(\mathcal{C}\circ\Lambda_{\mathcal{C}}\circ\Lambda_{n_k}\circ\mathcal{C}_{n_k})].
\end{eqnarray}
The probability  of  each sequence is $\text{Tr}[E_\psi\mathcal{V}_{\textbf{n}_\textbf{m}}(\rho_\psi)]$, and the averaged  sequence fidelity $F_{\overline{\text{seq}}}(m,\psi)$ is obtained by averaging over $N$ random sequences. 
The composite depolarizing parameter $p_{\overline{\mathcal{C}}}$ is extracted by fitting $F_{\overline{\text{seq}}}(m,\psi)$ to the exponential model. This coefficient yields the error rate of the deterministic Clifford gate $\mathcal{C}$ via the relation of $r_{\overline{\mathcal{C}}} = (1-p_{\overline{\mathcal{C}}}/p)(d-1)/d$.

\begin{figure}[t]
\includegraphics{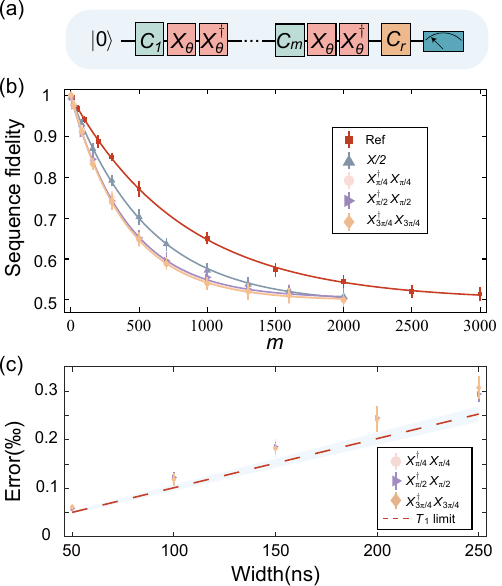}
\caption{CIRB experiments for single-qubit gates.
(a) Quantum circuit for benchmarking non-Clifford single-qubit gates $X_\theta$. 
(b) Sequence fidelity as a function of the number of Clifford gates $m$ for RB, IRB, and CIRB experiments. 
Error bars are the standard deviations from the mean estimated over {30} randomized realizations.
(c) Gate error rate as a function of gate width obtained from fitting the decay curves measured in CIRB experiments. Error bars are the estimated $95\%$ confidence intervals of the fitting. {The red dashed line represents the estimated $T_1$-limited error rate, and the blue shaded region indicates its $95\%$ confidence interval.}}
\label{fig2}
\end{figure}

However, owing to the closure property of the Clifford group, standard IRB  has fundamental limitations for characterizing non-Clifford gates. 
Here, as depicted in Fig.~\ref{fig1}(c), we demonstrate that benchmarking a general gate $G$ is feasible if an ancillary quantum control gate  $\mathcal{A}$ can be found such that it converts the non-Clifford target gate into a paired Clifford gate, i.e., $\mathcal{A}G = I$, where $I$ denotes the identity gate. 
Specifically, analogous  to standard IRB, CIRB is implemented by replacing the fixed  Clifford element with the paired Clifford gate within the IRB sequence, and the final operation ensures that the full sequence acts as an identity operation.
Obviously, the incorporation of the ancillary gate introduces more complex gate error channels, raising the difficulty of characterizing the target gate. 
To mitigate this complication, we assume the relation $\mathcal{A}\circ\Lambda_{\mathcal{A}}\circ G\circ \Lambda_{{G}} = \mathcal{A}\circ G \circ \Lambda_{\mathcal{A}} \circ \Lambda_{{G}}$, which is feasible in practical experiments by designing a suitable ancillary gate $\mathcal{A}$. 
In this scenario, the total sequence is modeled as
\begin{eqnarray}
\label{EqCIRB}
\mathcal{T}_{\textbf{n}_\textbf{m}} &=& \Lambda_{n_{m+1}}\circ\mathcal{C}_{n_{m+1}}\circ \\ \notag
&&[\bigcirc^{m}_{k=1}(\mathcal{A}\circ G \circ \Lambda_{\mathcal{A}} \circ \Lambda_{{G}}\circ\Lambda_{n_k}\circ\mathcal{C}_{n_k})].
\end{eqnarray}
The sequence fidelity $F_{{\widetilde{\text{seq}}}}(m,\psi)$ is obtained by averaging over $N$ random sequences, where each sequence yields a probability  $\text{Tr}[E_\psi\mathcal{T}_{\textbf{n}_\textbf{m}}(\rho_\psi)]$. 
The composite depolarizing parameter $p_{{\widetilde{\mathcal{C}}}}$ is extracted by fitting $F_{{\widetilde{\text{seq}}}}(m,\psi)$ to the exponential model, which yields the error rate of the paired Clifford gate ${\mathcal{A}G}$ via  $r_{{\widetilde{\mathcal{C}}}} = (1-p_{{\widetilde{\mathcal{C}}}}/p)(d-1)/d$. 
To deduce the error rate $r_G$ of the target gate $G$ from the composite error rate $r_{{\widetilde{\mathcal{C}}}}$, we can design the auxiliary gate $\mathcal{A}$ to have error channels similar to those of the target gate $G$, i.e., $\mathcal{A} = G^\dagger$, which gives the approximation $r_G \approx r_{\mathcal{A}} \approx r_{{\widetilde{\mathcal{C}}}}/2$. 
Therefore, with a properly engineered ancillary gate,  we can benchmark arbitrary quantum gates.
One of the practical methods for applying the error-separation relation 
\(r_G \approx r_A \approx r_{{\widetilde{\mathcal{C}}}}/2\) to unitary target gates is to implement
the auxiliary gate in a time-reversed manner, such that the target and
auxiliary gates share approximately the same duration, control trajectory,
and dominant noise processes, ensuring \(\Lambda_A \approx \Lambda_G\).
Moreover, the noise is assumed to be weak, approximately Markovian, and
effectively depolarized by the random benchmarking twirl, consistent with
the gate-independent noise assumption of the RB framework. These conditions
are naturally satisfied by a broad class of gates in leading experimental
platforms, as demonstrated by the single-qubit, two-qubit, and single-qutrit
examples below. When these conditions are only approximately satisfied, the
extracted \(r_G\) still provides a practical estimate of the target-gate
error, constituting a rigorous upper bound under the time-reversal protocol.

\begin{figure*}[t]
\includegraphics{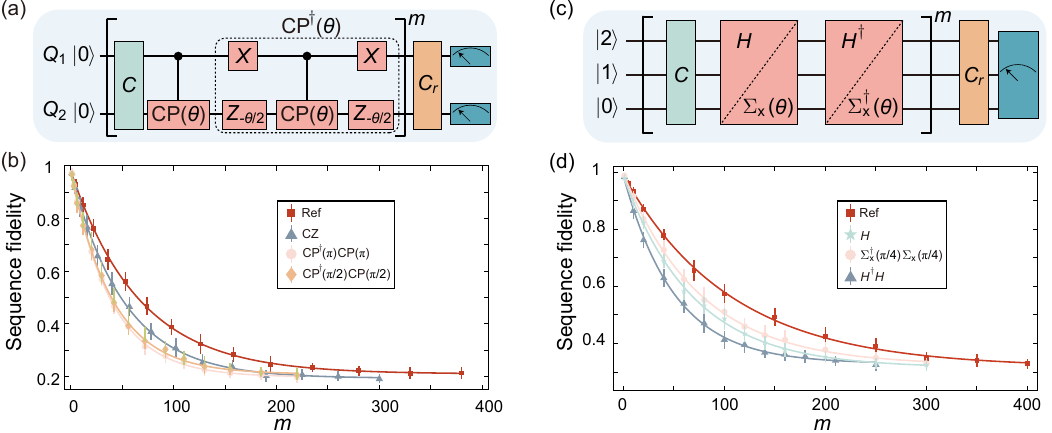}
\caption{Experimental CIRB for two-qubit and single-qutrit gates.
(a) and (c) Quantum circuits for benchmarking the non-Clifford two-qubit gate $\text{CP}(\theta)$ and the single-qutrit gates $\sum_x(\theta)$ and $H$.
(b) and (d) Sequence fidelities as a function of the number of Clifford gates $m$ for two-qubit and single-qutrit systems,  measured from RB, IRB, and CIRB experiments.}
    \label{fig3}
\end{figure*}

We experimentally implement this protocol in a superconducting quantum circuit~\cite{Koch2007, blais2021}, where a fixed-frequency transmon qubit $Q_1$ ($\omega_1/2\pi = ~4.77$ GHz) and a tunable-frequency transmon qubit $Q_2$ ($\omega^{\text{idle}}_2/2\pi = ~4.70$ GHz) couple to a common tunable coupler $Q_c$ ($\omega^{\text{idle}}_c/2\pi = ~6.38$ GHz). 
The systematic Hamiltonian ($\hbar =1$ hereafter) is 
\begin{eqnarray}
\label{EqS}
\mathcal{H} &=& \sum_{i=1,2,c} \omega_ia^\dagger_i a_i +\frac{\alpha_i}{2}a^\dagger_ia^\dagger_i a_i a_i+ \sum_{i\ne j} g_{ij}a^\dagger_i a_j,
\end{eqnarray}
where $a^\dagger_i$ ($a_i$) is the corresponding creation (annihilation) operator, $\alpha_i$  denotes the anharmonicity, $g_{12}/2\pi = ~3.5$ MHz is the direct coupling strength between the two qubits, while $g_{1c}/2\pi= ~132$ MHz and $g_{2c}/2\pi = ~100$ MHz are the coupling strength between the coupler and each qubit, respectively. 
More details about the device and experimental setup can be found in Ref.~\cite{supplement}

We first validate the CIRB method for arbitrary single-qubit gates using qubit $Q_1$. 
Single-qubit gates are realized via $50$-ns cosine-shaped microwave pulses, where a derivative envelope is superimposed on the quadrature waveform to minimize leakage errors caused by the weak anharmonicity of the transmon~\cite{Motzoi2009,Gambetta2011}. 
Furthermore, single-qubit gates are calibrated via a sequential scheme~\cite{Yuan2015,Hou2019,Li2024} that amplifies small rotation angles and phase errors through pulse repetition. 
In our experiment, we conduct standard RB experiments as a reference using the single-qubit Clifford generating set of $\{I,\pm X/2,\pm Y/2,\pm X,\pm Y\}$. 
In addition, we conduct IRB experiments for the $X/2$ gate to serve as a control benchmark. 
Then, as illustrated in Fig.~\ref{fig2}(a), we perform CIRB experiments for the $X_{\pi/4}$, $X_{\pi/2}$ and $X_{3\pi/4}$ gates paired with their corresponding auxiliary control gates $X^{\dagger}_{\pi/4}$, $X^{\dagger}_{\pi/2}$ and $X^{\dagger}_{3\pi/4}$. 
These auxiliary gates are implemented using simple time-reversal protocols of the target gates, ensuring nearly identical error channels between the target and auxiliary gate operations. 
Figure \ref{fig2}(b) shows the measured average gate fidelities versus sequence length $m$ from the above experiments. 
The difference between the reference RB and IRB experiments yields a gate error rate of ${2.8(4)\times10^{-4}}$ for the $X/2$ gate. 
The differences between the reference RB and CIRB experiments yield composite gate error rates of ${5.8(4)\times10^{-4}}$,  ${5.9(5)\times10^{-4}}$, and ${6.2(4)\times10^{-4}}$ for $X^{\dagger}_{\pi/4}X_{\pi/4}$, $X^{\dagger}_{\pi/2}X_{\pi/2}$, and $X^{\dagger}_{3\pi/4}X_{3\pi/4}$, respectively.
With all gate operations fully calibrated to suppress systematic errors,  the error rates for the individual target gates $X_{\pi/4}$,  $X_{\pi/2}$ and  $X_{3\pi/4}$ can be approximately separated from the composite gate error rates and calculated as  ${2.9(2)\times10^{-4}}$, ${2.9(3)\times10^{-4}}$, and  ${3.1(2)\times10^{-4}}$, respectively. 
Furthermore, we perform CIRB experiments for the $X_{\pi/4}$,  $X_{\pi/2}$ and  $X_{3\pi/4}$ gates at various gate widths. 
Figure \ref{fig2}(c) shows the extracted gate error rates as a function of the gate widths. 
The error rates of all gates approach the  $T_1$ limit, further confirming that the CIRB method performs as effectively as the IRB protocol. Additionally, extended data for benchmarking $X_{k\pi/8}$ $(k=1,\dots,8)$ using the CIRB method are given in Ref.~\cite{supplement}.

We also validate the CIRB method for non-Clifford two-qubit gates using an adiabatic controlled-phase (CP) gate protocol with two qubits and a tunable coupler~\cite{Collodo2020,Xu2020}. 
To realize two-qubit CP gates, we apply an {80}-ns flux pulse to the coupler with a ``Slepian" envelope and variable amplitudes~\cite{Martinis2014}. 
Conditional phase shifts are calibrated using conditional Ramsey experiments, which also give the parasitic single-qubit phases to be compensated by virtual-$Z$ gates~\cite{McKay2017}. 
Then, we conducted two-qubit RB experiments as a reference, alongside IRB measurements for the 
$\text{CZ}$ gate serving as a control benchmark.
In addition, as shown in Fig.~\ref{fig3}(a), we perform CIRB experiments for the $\text{CP}({\pi/2})$ and $\text{CP}({\pi})$ gates paired with the corresponding auxiliary control gates $\text{CP}^{\dagger}({\pi/2})$ and $\text{CP}^{\dagger}({\pi})$. 
The auxiliary control gates are implemented via single-qubit rotations to the $\text{CP}$ gates, aligning the error channels of the target and auxiliary gate operations. 
Figure \ref{fig3}(b) shows the measured average gate fidelities as a function of the sequence length $m$ from the above experiments.
With an exponential fit, we extract gate error rates of {3.1(6)\(\times10^{-3}\)}, {7.7(7)\(\times10^{-3}\)}, and {7.0(9)\(\times10^{-3}\)} for the $\text{CZ}$, $\text{CP}^{\dagger}({\pi})\text{CP}({\pi})$, and $\text{CP}^{\dagger}({\pi/2})\text{CP}({\pi/2})$, respectively.  
Since CP gates and their auxiliary counterparts form repeated gate pairs comprising CP and single-qubit gates, the CP gate error rates can be approximately extracted as {3.1(3)\(\times10^{-3}\)} and  {2.8(5)\(\times10^{-3}\)} for $\text{CP}({\pi})$ and $\text{CP}({\pi/2})$, respectively. These results show that our CIRB method is reliable for characterizing non-Clifford two-qubit gates. In addition, the two-qubit gate errors observed here arise from decoherence and pulse-induced errors~\cite{supplement}.



Finally, we benchmark non-Clifford qutrit gates with the CIRB method using the three lowest energy levels $\{|0\rangle,|1\rangle,|2\rangle\}$ of the transmon $Q_1$.
The single-qutrit Clifford group contains 216 elements, which can be expressed as the product $\mathcal{P}_3\mathcal{N}_3$, with a 9-element Pauli group $\mathcal{P}_3$ and a 24-element non-Pauli subset $\mathcal{N}_3$. 
The Pauli group is generated by the gate set $\{I,J_x, J_z\}$ with $J_i$ being generalized Pauli matrices for spin-1, and the non-Pauli subset is generated by $\{ I, H, H^\dagger, S, S^\dagger\}$ with qutrit Hadamard gate $H$ and phase gate $S$, where each generator is constructed from  rotation operations on the two-level subspaces $\{|0\rangle,|1\rangle\}$ and $\{|1\rangle,|2\rangle\}$~\cite{Morvan2021, supplement}. 
The non-Clifford gates considered here are generated from rotations about the $\Sigma_x = \sigma^{01}_x+\sigma^{12}_x$ axis within the qutrit Hilbert space and precisely calibrated via a developed multilevel quantum parameter estimation protocol~\cite{Li2025}.
Then, we perform qutrit RB experiments as a reference and IRB experiments for the $H$ gate as a control benchmark. 
In addition, as shown in Fig.~\ref{fig3}(c), we perform CIRB experiments for the $\Sigma_x({\pi/4})$ and ${H}$ gates paired with the corresponding auxiliary control gates $\Sigma_x^{\dagger}({\pi/4})$ and ${H}^{\dagger}$. 
Auxiliary controls are realized following a time-reversal protocol similar to that used in the single-qubit case.
From Fig. \ref{fig3}(d), we obtain the gate error rates of {3.4(6)\(\times10^{-3}\)}, {6.8(8)\(\times10^{-3}\)}, and {2.5(4)\(\times10^{-3}\)} for the ${H}$ gate, ${H}^{\dagger}{H}$, and $\Sigma_x^{\dagger}({\pi/4})\Sigma_x({\pi/4})$, respectively.  
Then, we extract the target gate error rates as {3.4(4)\(\times10^{-3}\)} and {1.2(2)\(\times10^{-3}\)} for ${H}$ and $\Sigma_x({\pi/4})$ gates, respectively. These observed errors also approach the decoherence limit~\cite{supplement}.


In conclusion, we have theoretically proposed and experimentally demonstrated a CIRB-based method to characterize non-Clifford quantum gates in a superconducting circuit.
This method represents a crucial development in quantum gate fidelity characterization, enabling precise quantification of non-Clifford gate error rates that conventional IRB protocols fail to resolve. 
The experimental results confirm that the error rates of the non-Clifford single-qubit, two-qubit, and single-qutrit gates can be precisely quantified when the target and auxiliary gates possess nearly identical error channels. Therefore, the CIRB framework provides a practical method for characterizing universal gate sets on superconducting hardware, filling a critical technical gap for experimental studies of quantum information processing reliant on non-Clifford gates. 
Additionally, when the time-reversal protocol is used in CIRB, the extracted error rate constitutes a rigorous upper bound, originating from the inherent insensitivity to noise along the dynamical evolution axis of the target non-Clifford gate.
Furthermore, beyond superconducting platforms, the core methodology can be generalized naturally to other quantum architectures, such as trapped ions~\cite{guo2024} and neutral atoms~\cite{bluvstein2026}, where high-fidelity non-Clifford operations are likewise indispensable for universal fault-tolerant quantum logic.

\bigskip

\acknowledgments
We thank Wen Zheng and Peisheng Huang for helpful discussions. 
This work is supported by the Innovation Program for Quantum Science and Technology (Grant No. 2021ZD0301700 and No. 2021ZD0301802), the National Key Research and Development Program of China (Grant No. 2022YFA1405300), the National Natural Science Foundation of China (Grant No. 12225405, No. 92576110, No. 12304287, No. 12304554, No. 12674605, and No. 92365206), the Guangdong Provincial Quantum Science Strategic Initiative (Grant No. GDZX2304002), and the NSF of Jiangsu Province (Grant No. BK20232002).



%

\end{document}


\title{Supplemental Material for ``Experimental Demonstration of Control-Assisted Interleaved Randomized Benchmarking in a Superconducting Circuit"}

\author{De-Jian Pan} 
\thanks{These authors contributed equally to this work.}

\author{Yu Zhao}  
\thanks{These authors contributed equally to this work.}
\affiliation{Key Laboratory of Atomic and Subatomic Structure and Quantum Control (South China Normal University), Ministry of Education,\\
Guangdong Basic Research Center of Excellence for Structure and Fundamental Interactions of Matter,\\
and School of Physics, South China Normal University, Guangzhou 510006, China}

\author{Wei-Xin Zhang} 

\author{Yuan-Ke Zhu} 

\affiliation{Key Laboratory of Atomic and Subatomic Structure and Quantum Control (South China Normal University), Ministry of Education,\\
Guangdong Basic Research Center of Excellence for Structure and Fundamental Interactions of Matter,\\
and School of Physics, South China Normal University, Guangzhou 510006, China}

\author{Qing-Xian Lv} 
\affiliation{Key Laboratory of Atomic and Subatomic Structure and Quantum Control (South China Normal University), Ministry of Education,\\
Guangdong Basic Research Center of Excellence for Structure and Fundamental Interactions of Matter,\\
and School of Physics, South China Normal University, Guangzhou 510006, China}
\affiliation{Guangdong Provincial Key Laboratory of Quantum Engineering and Quantum Materials,\\
Guangdong-Hong Kong Joint Laboratory of Quantum Matter, and Frontier Research Institute for Physics,\\
South China Normal University, Guangzhou 510006, China}

\author{Ji Chu} 
\affiliation{International Quantum Academy, Shenzhen 518048, China}

\author{\\Hai-Feng Yu} 
\affiliation{Beijing Key Laboratory of Fault-Tolerant Quantum Computing, Beijing Academy of Quantum Information Sciences, Beijing 100193, China}
\affiliation{Hefei National Laboratory, Hefei 230088, China}

\author{Yang Yu} 
\affiliation{National Laboratory of Solid State Microstructures,
 School of Physics, Nanjing University, Nanjing 210093, China}
 \affiliation{Shishan Laboratory, Suzhou Campus of Nanjing University, Suzhou 215163, China}
\affiliation{Hefei National Laboratory, Hefei 230088, China}

\author{Zheng-Yuan Xue}
\email{zyxue83@163.com}
\affiliation{Key Laboratory of Atomic and Subatomic Structure and Quantum Control (South China Normal University), Ministry of Education,\\
Guangdong Basic Research Center of Excellence for Structure and Fundamental Interactions of Matter,\\
and School of Physics, South China Normal University, Guangzhou 510006, China}
\affiliation{Guangdong Provincial Key Laboratory of Quantum Engineering and Quantum Materials,\\
Guangdong-Hong Kong Joint Laboratory of Quantum Matter, and Frontier Research Institute for Physics,\\
South China Normal University, Guangzhou 510006, China}
\affiliation{Hefei National Laboratory, Hefei 230088, China}

\author{Hui Yan}
\email{yanhui@scnu.edu.cn}

\affiliation{Key Laboratory of Atomic and Subatomic Structure and Quantum Control (South China Normal University), Ministry of Education,\\
Guangdong Basic Research Center of Excellence for Structure and Fundamental Interactions of Matter,\\
and School of Physics, South China Normal University, Guangzhou 510006, China}
\affiliation{Guangdong Provincial Key Laboratory of Quantum Engineering and Quantum Materials,\\
Guangdong-Hong Kong Joint Laboratory of Quantum Matter, and Frontier Research Institute for Physics,\\
South China Normal University, Guangzhou 510006, China}
\affiliation{Hefei National Laboratory, Hefei 230088, China}

\author{Shi-Liang Zhu}
\email{slzhu@scnu.edu.cn}
\affiliation{Key Laboratory of Atomic and Subatomic Structure and Quantum Control (South China Normal University), Ministry of Education,\\
Guangdong Basic Research Center of Excellence for Structure and Fundamental Interactions of Matter,\\
and School of Physics, South China Normal University, Guangzhou 510006, China}
\affiliation{Guangdong Provincial Key Laboratory of Quantum Engineering and Quantum Materials,\\
Guangdong-Hong Kong Joint Laboratory of Quantum Matter, and Frontier Research Institute for Physics,\\
South China Normal University, Guangzhou 510006, China}
\affiliation{Hefei National Laboratory, Hefei 230088, China}
\affiliation{Quantum Science Center of Guangdong-Hong Kong-Macao Greater Bay Area, Shenzhen 518045, China}

\author{Sai Li}
\email{ lisai@scnu.edu.cn}
\affiliation{Key Laboratory of Atomic and Subatomic Structure and Quantum Control (South China Normal University), Ministry of Education,\\
Guangdong Basic Research Center of Excellence for Structure and Fundamental Interactions of Matter,\\
and School of Physics, South China Normal University, Guangzhou 510006, China}
\affiliation{Guangdong Provincial Key Laboratory of Quantum Engineering and Quantum Materials,\\
Guangdong-Hong Kong Joint Laboratory of Quantum Matter, and Frontier Research Institute for Physics,\\
South China Normal University, Guangzhou 510006, China}

\maketitle

\section{Device and measurement setup}
\label{sec:exp_detail}

The device used in our experiment consists of three superconducting transmons~\cite{Koch2007}: a fixed-frequency transmon qubit \(Q_1\), a frequency-tunable transmon qubit \(Q_2\), and a frequency-tunable coupler \(C\). The coupled system can be labeled as  $\lvert Q_1 C Q_2\rangle$ in the qubit--coupler--qubit basis, and its Hamiltonian is given in Eq.~(4) of the main text. Relevant device parameters are
summarized in Table~\ref{TableS1}. 

\begin{figure}[t]
\includegraphics{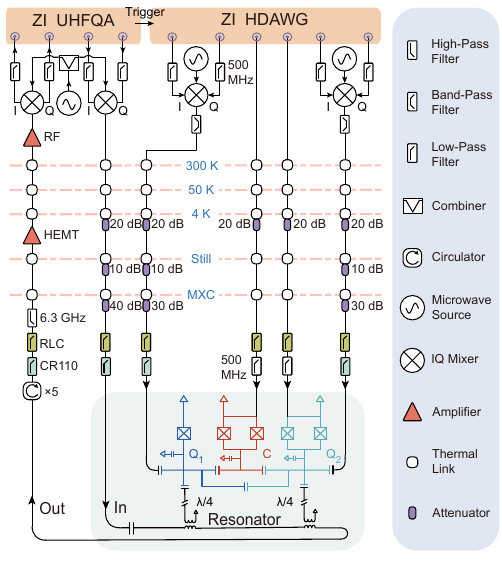}
\caption{System wiring and circuit components.}
\label{figs1}
\end{figure}

 Experimental wiring and measurement circuits are shown in Fig.~\ref{figs1}. The device is packaged in a sample box and cooled to a base temperature of \(\sim10~{\rm mK}\) in a BlueFors LD400 dilution refrigerator. Microwave drive signals for $Q_1$, $Q_2$ and the readout channel are generated within an IQ modulator by mixing in-phase and quadrature (IQ) baseband signals with a local oscillator (LO). We use a Zurich Instruments high-density arbitrary waveform generator (ZI HDAWG) to generate the IQ baseband signals for $Q_1$ and $Q_2$. The ZI HDAWG also provides flux-bias signals for tuning the frequencies of $Q_2$ and $C$. We use a Zurich Instruments ultra-high-frequency quantum analyzer (ZI UHFQA) to generate the IQ baseband signals for the readout channel. The  readout signal is amplified sequentially through a high-electron-mobility transistor (HEMT) amplifier at the $4~{\rm K}$ stage and a commercial low-noise RF amplifier at room temperature. After down-conversion, the readout signal is digitized by the analog-to-digital converter (ADC) channels of the ZI UHFQA.

\section{Generation of the Clifford groups}
\label{clifford_gate}

In our experiment, we realize control-assisted interleaved
randomized benchmarking (CIRB) using the Clifford groups.
Here, we briefly introduce these Clifford groups and their decompositions into native gate sets  for the
single-qubit, two-qubit, and single-qutrit cases.

\subsection{Single-qubit Clifford group}

\begin{table}[t]
\caption{Device parameters.}
\begin{tabular}{lcc}
\hline
Parameter & \(Q_1\) & \(Q_2\) \\
\hline
Qubit frequency, \(\omega_Q/2\pi\) 
& \(4.77~{\rm GHz}\) 
& \(4.70~{\rm GHz}\) \\
Readout frequency, \(\omega_R/2\pi\) 
& \(7.03~{\rm GHz}\) 
& \(7.00~{\rm GHz}\) \\
Anharmonicity, \(\alpha/2\pi\) 
& \(-220~{\rm MHz}\) 
& \(-222~{\rm MHz}\) \\
Qubit-coupler coupling, \(g_{jC}/2\pi\) 
& \(132~{\rm MHz}\) 
& \(100~{\rm MHz}\) \\
Coupler idle frequency, \(\omega_{C,{\rm idle}}/2\pi\) 
& \multicolumn{2}{c}{\(6.38~{\rm GHz}\)} \\
Residual \(ZZ\) coupling, \(\zeta_{ZZ}/2\pi\) 
& \multicolumn{2}{c}{\(8.9~{\rm kHz}\)} \\
\hline
\end{tabular}
\label{TableS1}
\end{table}

The single-qubit Clifford group contains 24 elements and can be generated
using the generators 
$\mathcal{G}_{1}=\{I,X_{\pm\pi/2},
Y_{\pm\pi/2},
X_{\pm\pi},
Y_{\pm\pi}\}$
~\cite{barends2014}, where $I$ is an identity operation, and $X_{\theta}
=e^{-i\frac{\theta}{2}\sigma_x}$ and $
Y_{\theta} = e^{-i\frac{\theta}{2}\sigma_y}$ are  rotations around the $\sigma_x$ and $\sigma_y$ axes. 
With the Clifford decomposition in Ref.~\cite{barends2014}, each single-qubit Clifford operation contains an average of 1.875 native gates.

\subsection{Two-qubit Clifford group}

The two-qubit Clifford group contains~11520 elements and can be generated using the generators $\mathcal{G}_{2} = \{\mathcal{G}_{1}^{Q_1},\mathcal{G}_{1}^{Q_2}, \text{CZ}\}$~\cite{barends2014}, where
$\mathcal{G}_{1}^{Q_1}$ and $\mathcal{G}_{1}^{Q_2}$ are the sets of generators of the single-qubit Clifford groups for qubits $Q_1$ and $Q_2$, and the $\text{CZ}$ entangling gate is used to generate two-qubit gate class. With the Clifford decomposition in Ref.~\cite{barends2014}, each two-qubit Clifford operation contains an average of 8.25 single-qubit gates and 1.5 CZ gates.

\subsection{Single-qutrit Clifford group}
\label{clifford_gateC}

The single-qutrit Clifford group contains 216 elements and can be   expressed as the product $\mathcal{P}_3\mathcal{N}_3$, with a 9-element Pauli group $\mathcal{P}_3$ and a 24-element non-Pauli subset $\mathcal{N}_3$. The Pauli group $\mathcal{P}_3$  is generated by the gate set $\{I,J_x, J_z\}$, where $J_x$ and $J_z$ denote generalized Pauli matrices for spin-1, given in the space $\{|0\rangle,|1\rangle,|2\rangle\}$ by 
\begin{equation}
J_x
=
\begin{pmatrix}
0&0&1\\
1&0&0\\
0&1&0
\end{pmatrix},
\qquad
J_z
=
\begin{pmatrix}
1&0&0\\
0&e^{2\pi {i}/3}&0\\
0&0&e^{-2\pi {i}/3}
\end{pmatrix}.
\label{eq:qutrit_pauli_XZ}
\end{equation}
Then, the Pauli group $\mathcal{P}_3$  is given by
\begin{equation}
\begin{split}
\mathcal{P}_3
=
\{
&I,\,
J_z,\,
J_z^2,\,
J_x,\,
J_x^2,\,
J_xJ_z,\,
J_xJ_z^2,\,
J_x^2J_z,\,
J_x^2J_z^2
\}.
\end{split}
\label{eq:qutrit_pauli_set}
\end{equation}
The non-Pauli subset $\mathcal{N}_3$ consists of selected products of elements of $\{I, H, H^\dagger, S, S^\dagger\}$, where $H$ and $S$ denote qutrit Hadamard and phase gates, given by
\begin{equation}
H
=
\frac{1}{\sqrt{3}}
\begin{pmatrix}
1&1&1\\
1&e^{2\pi {i}/3}&e^{-2\pi {i}/3}\\
1&e^{-2\pi {i}/3}&e^{2\pi {i}/3}
\end{pmatrix},
S
=
\begin{pmatrix}
1&0&0\\
0&1&0\\
0&0&e^{2\pi {i}/3}
\end{pmatrix}.
\label{eq:qutrit_HS}
\end{equation}
After that, the non-Pauli subset $\mathcal{N}_3$ is given by
\begin{align}
 \mathcal{N}_3=\{&
I,\ H,\ H^\dagger,\ S,\ S^\dagger,\ H^2,\ HS,\ SH,
H^\dagger S^\dagger,\ S^\dagger H^\dagger,
\nonumber\\
&
\ H^\dagger S,\ 
S^\dagger H,\ HS^\dagger H,\ HS^\dagger H^\dagger,
SH^\dagger S^\dagger,\ SHS^\dagger,
\nonumber\\
&
\ S^\dagger HS,\ 
S^\dagger H^\dagger S,\ H^2S^\dagger,\ H^2S,
HSH,\ HSH^\dagger,
\nonumber\\
&
\ HS^\dagger,\ SH^\dagger
\}.
\label{eq:symplectic_set}
\end{align}
With this product decomposition into $\mathcal{P}_3\mathcal{N}_3$, the single-qutrit Clifford group can be readily constructed.

Specifically, we need to realize the gate sets $\{I,J_x, J_z\}$ and  $\{I, H, H^\dagger, S, S^\dagger\}$. Here, $J_z$, $S$, and $S^\dagger$ phase gates are realized  by virtual-$Z$ gates~\cite{McKay2017}. The qutrit Pauli $J_x$ gate is synthesized from two sequential native
\(\pi\)-rotations as $J_x= Y_{\pi}^{01} Y_{\pi}^{12}$.   
The qutrit Hadamard gate $H$ is synthesized via~\cite{Morvan2021}
\begin{align}
H
&=
Y_{\pi/2}^{12}
Y_{\beta}^{01}
D_1
Y_{\pi/2}^{12}
D_2,
\label{eq:qutrit_H_synthesis}
\end{align}
where $\beta=2\arccos\left( {1}/{\sqrt{3}}\right)$, 
$D_1
=
{\rm diag}(1,-1,-i)$, and
$D_2={\rm diag}(1,1,-1)$. The phase operations $D_1$, $D^\dagger_1$, and $D_2$ are also implemented via virtual-$Z$ gates.  The qutrit Hadamard-like gate $H^\dagger$ is synthesized from a time-reversed sequence of the gate $H$.


In summary, the single-qutrit Clifford group can be constructed using 
the native gate set
$\{Y_{\pi}^{01},Y_{\beta}^{01},Y_{\pi}^{12},
Y_{\pi/2}^{12}
\}$
together with virtual-\(Z\) gates.
With the product decomposition into $\mathcal{P}_3\mathcal{N}_3$, each single-qutrit Clifford operation contains an average of 5.5046 native gates. Our product decomposition of the single-qutrit Clifford group presents an intuitive, straightforward, and practical way for randomized benchmarking compared with previous numerical approach~\cite{Morvan2021}.


\section{Gate implementation}

To perform CIRB, we need to experimentally implement native gates, to-be-benchmarked target gates and ancillary gates for the single-qubit, two-qubit, and single-qutrit cases. Here, we proceed to describe these gate implementations and calibrations.

\subsection{Single-qubit gates}

The single-qubit gates implemented in CIRB can be written as 
\begin{equation}
R_{\phi}(\theta)
=
\exp\left[
-i\frac{\theta}{2}
\left(
\cos\phi\,\sigma_x
+
\sin\phi\,\sigma_y
\right)
\right].
\end{equation}
All gates are implemented via cosine-shaped microwave pulses with a duration of $50~{\rm ns}$, where the technique of ``derivative removal by adiabatic gate'' (DRAG) is applied to minimize leakage errors caused by the weak anharmonicity of the transmon~\cite{Motzoi2009,Gambetta2011}.  Additionally, single-qubit gates are calibrated via a sequential scheme~\cite{Yuan2015,Hou2019,Li2024} that amplifies small rotation angles and phase errors through pulse repetition.

\begin{figure}[t]
\includegraphics{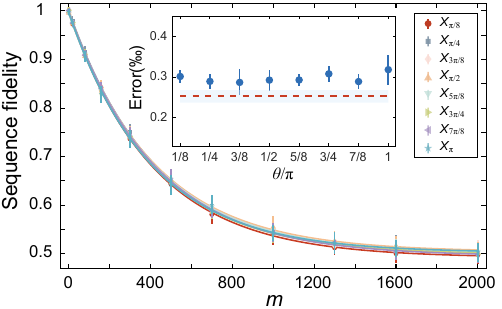}
\caption{Sequence fidelity as a function of the number of Clifford gates $m$ for  benchmarking $X_{k\pi/8}$ gates using CIRB method. 
Error bars are the standard deviations from the mean estimated over 30 randomized realizations. Inset is the extracted gate error rates for $X_{\theta}$ gates. Error bars are the estimated $95\%$ confidence intervals of the fitting. The red dashed line represents the estimated $T_1$-limited error rate, and the blue shaded region indicates its $95\%$ confidence interval.
}
\label{figs2}
\end{figure}

In the main text, we show the results of CIRB experiments for the $X_{\pi/4}$, $X_{\pi/2}$, and $X_{3\pi/4}$ gates.  To show the general applicability of the CIRB method, as shown in Fig.~\ref{figs2}, we further perform CIRB experiments for benchmarking $X_{k\pi/8}$ $(k=1,\dots,8)$ gates. 
All $X_{k\pi/8}$ gates exhibit similar decay behavior, with extracted gate fidelities of approximately \(99.97\%\), close to the $T_1$-limited performance of the device.

\subsection{Two-qubit controlled-phase gates}
\label{sec:two_qubit_cp_realization}

The two-qubit controlled-phase (CP) gates implemented in the main text are
${\rm CP}(\theta)= {\rm diag}(1,1,1,e^{i\theta})$. The CP gates are  generated by a fast adiabatic gate protocol with two qubits and a tunable coupler~\cite{Collodo2020,Xu2020}. Here, we apply an {80}-ns flux pulse to the coupler with a ``Slepian" envelope and variable amplitudes~\cite{Martinis2014} to implement the CP gates. Different CP gates are realized by tuning the  flux-pulse amplitude. 
Then, we perform conditional Ramsey experiments to calibrate conditional phase shifts, which also yield the parasitic single-qubit phases to be compensated by virtual-$Z$ gates~\cite{McKay2017}. Additionally, we implement these conditional Ramsey measurements using repeated sequences of CP gates to maximize the calibration accuracy of all phases.

To perform CIRB for the CP gates, we construct their auxiliary gates $\text{CP}^\dagger$  using single-qubit rotations tailored to the CP gates, while aligning the error channels of the CP and $\text{CP}^\dagger$ gates. Specifically, the $\text{CP}^\dagger$ gates are constructed as
\begin{equation}
\text{CP}^\dagger(\theta)
=
(X\otimes
Z_{-{\theta}/{2}})
{\rm CP}(\theta)(X\otimes
Z_{-{\theta}/{2}}).
\label{eq:cp_inverse_construction}
\end{equation}
With this construction, it follows that $\text{CP}^\dagger(\theta)\text{CP}(\theta)$ is equivalent to applying the composite operation ${\rm CP}(\theta)(X\otimes Z_{-{\theta}/{2}})$ twice in sequence. Then, the infidelity of the $\text{CP}(\theta)$ gate can be inferred to be half of the $\text{CP}^\dagger(\theta)\text{CP}(\theta)$  gate errors, with the single-qubit gate errors subtracted. The experimental results in the main text verify this gate error inference. 

\subsection{Single-qutrit gates}
\label{sec:qutrit_gate_realization}

As introduced in Sec.~\ref{clifford_gateC}, the single-qutrit Clifford group is constructed using 
the native gate set
$\{Y_{\pi}^{01},Y_{\beta}^{01},Y_{\pi}^{12},
Y_{\pi/2}^{12}
\}$
together with virtual-\(Z\) gates. 
These native gates are implemented similarly to single-qubit gates with a gate duration of $50$~ns and are also calibrated via a sequential scheme~\cite{Yuan2015,Hou2019,Li2024}, in subspaces $\{|0\rangle,|1\rangle\}$ and $\{|1\rangle,|2\rangle\}$, respectively.
The non-Clifford qutrit gate $\Sigma_x(\theta)$ considered in the main text is implemented by simultaneously driving the two adjacent transitions ${|0\rangle \leftrightarrow |1\rangle}$ and ${|1\rangle \leftrightarrow |2\rangle}$ with two $50$-ns pulses, and the corresponding operation is
\begin{equation}
\Sigma_x(\theta)
=
\exp\left[
-i\theta
\left(
\sigma_x^{01}+\sigma_x^{12}
\right)
\right],
\label{eq:qutrit_Sx_operator}
\end{equation}
which is precisely calibrated via a multilevel quantum parameter estimation protocol~\cite{Li2025}, in which the couplings for the two adjacent transitions ${|0\rangle \leftrightarrow |1\rangle}$ and ${|1\rangle \leftrightarrow |2\rangle}$ are determined simultaneously.
Additionally, to perform CIRB for the $\Sigma_x(\theta)$ and $H$ gates, we construct their auxiliary gates $\Sigma^\dagger_x(\theta)$ and $H^\dagger$ using simple time-reversal protocols of the target gates, i.e., $\Sigma_x^\dagger(\theta)=\Sigma_x(-\theta)$, with these auxiliary operations also precisely calibrated. Then, we implement RB, IRB and CIRB experiments  in the main text using these calibrated single-qutrit gates.

\begin{table}[t]
    \centering
    \caption{Decoherence times used to estimate the decoherence-limited gate errors.}
    \label{tab:coherence_times}
    \small
    \renewcommand{\arraystretch}{1.4}
    \setlength{\tabcolsep}{3pt}

    \begin{tabular*}{\columnwidth}
        {@{\extracolsep{\fill}}lccccc@{}}
        \hline\hline
        Gate & Mode & Transition
        & \shortstack{$T_1$($\mu$s)}
        & \shortstack{$T_2^{\mathrm{echo}}$($\mu$s)}
        & \shortstack{$T_2$($\mu$s)} \\
        \hline
        \multirow{3}{*}{\shortstack[l]{Single-qubit /\\Single-qutrit}}
        & \multirow{3}{*}{$Q_1$}
        & $0\!-\!1$ & 65.9 & 93.3 & 40.5 \\
        & & $1\!-\!2$ & 27.0 & 32.6 & 26.8 \\
        & & $0\!-\!2$ & --   & 40.1 & 22.1 \\
        \hline
        \multirow{2}{*}{$\mathrm{CP}(\pi/2)$}
        & $Q_1$ & $0\!-\!1$ & 52.2$^{*}$ & 27.7$^{*}$ & 17.5$^{*}$ \\
        & $Q_2$ & $0\!-\!1$ & 29.3$^{*}$ & 25.2$^{*}$ & 10.3$^{*}$ \\
        \hline
        \multirow{2}{*}{$\mathrm{CP}(\pi)$}
        & $Q_1$ & $0\!-\!1$ & 52.3$^{*}$ & 24.9$^{*}$ & 16.2$^{*}$ \\
        & $Q_2$ & $0\!-\!1$ & 21.0$^{*}$ & 17.6$^{*}$ & 8.3$^{*}$ \\
        \hline\hline
    \end{tabular*}
    \vspace{3pt}
\parbox{\columnwidth}{\footnotesize
$^{*}$ Effective decoherence times during the two-qubit gate operation.
}
\end{table}

\section{Gate error analysis}
\label{sec:cirb_fidelity_error}

In the main text, IRB and CIRB are employed to characterize general gates for single-qubit, two-qubit, and single-qutrit cases. Here, we estimate the main error sources and analyze their contributions to the infidelity of single-qubit, two-qubit, and single-qutrit gate operations.

\begin{table}[t]
    \centering
    \caption{Gate errors obtained from CIRB experiments,
estimated decoherence-limited errors, and unwanted-transition errors. The uncertainties in parentheses indicate the half-widths
of the 95\% confidence intervals.}
    \label{tab:gate_errors}
    \small
    \renewcommand{\arraystretch}{1.4}
    \setlength{\tabcolsep}{3pt}

\begin{tabular*}{0.85\columnwidth}
    {@{\extracolsep{\fill}}lccc@{}}
        \hline\hline
        Gate
        & $r_{\mathrm{exp}}$ (\%)
        & $r_{\mathrm{dec}}$ (\%)
        & $r_{\mathrm{unw}}$ (\%) \\
        \hline
        $X_{\pi/4}$   & 0.029(2)
        & \multirow{3}{*}{0.025} & -- \\
        $X_{\pi/2}$   & 0.029(3) & & -- \\
        $X_{3\pi/4}$  & 0.031(2) & & -- \\
        \hline
        $H$                & 0.34(4) & 0.33 & -- \\
        $\Sigma_x(\pi/4)$  & 0.12(2) & 0.11 & -- \\
        \hline
        $\mathrm{CP}(\pi/2)$ & 0.28(5) & 0.16 & 0.13(3) \\
        $\mathrm{CP}(\pi)$   & 0.31(3) & 0.19 & 0.12(3) \\
        \hline\hline
    \end{tabular*}
\end{table}

\subsection{Single-qubit gate errors}
\label{sec:single_qubit_cirb_error}

In our experiments, single-qubit gate infidelity can originate from decoherence effects and microwave pulse imperfections. Pulse-related errors due to pulse-amplitude imperfections and finite DRAG correction are largely suppressed via pre-calibration. Additionally,  since IRB and CIRB exhibit an echo-like error suppression effect, dephasing errors contribute slightly to single-qubit gate infidelity.  Therefore, the dominant error source for single-qubit gates is energy relaxation, whose contribution can be evaluated via 
\begin{equation}
r_{\rm dec}^{1Q}
\simeq
\frac{t^{1Q}_g}{3T_1},
\label{eq:single_qubit_coherence_fidelity}
\end{equation}
where $t^{1Q}_g$ is the single-qubit gate duration. For a $50$-ns single-qubit gate, with the decoherence parameters {listed in Table~\ref{tab:coherence_times}, the energy relaxation errors can be given as $r_{\rm dec}^{1Q} \simeq 2.5\times10^{-4}$. As listed in Table~\ref{tab:gate_errors},} we find that all single-qubit gate errors measured in our experiments approach the estimated infidelities.

\subsection{Two-qubit gate errors}
\label{sec:two_qubit_cirb_error}

\begin{figure}[t]
\includegraphics[width=\columnwidth]{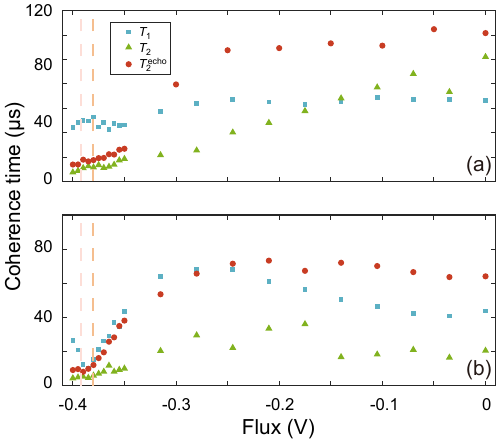}
\caption{Flux-bias dependence of the decoherence times of
$Q_1$ (top) and $Q_2$ (bottom).
The energy-relaxation time $T_1$ (blue squares),
Ramsey decoherence time $T_2$ (green triangles), and
spin-echo decoherence time $T_2^{\mathrm{echo}}$ (red circles)
are measured as functions of the coupler flux bias.
The two vertical dashed lines indicate the bias points
corresponding to the $\mathrm{CP}(\pi)$ and
$\mathrm{CP}(\pi/2)$ gates.}
\label{figs3}
\end{figure}

Two-qubit gate infidelity mainly originates from decoherence effects and pulse-induced errors. To evaluate the decoherence contributions, we measure all decoherence times at different flux biases shown in Fig.~\ref{figs3}, since flux pulses on the coupler induce variations in qubits' decoherence times.  As listed in Table~\ref{tab:coherence_times}, their effective times during the CP gate are obtained by integrating the error rates of each decoherence time over different flux biases weighted by the actual ``Slepian" pulse shape. Then, 
the contribution from decoherence effects is estimated as~\cite{Xu2020}
\begin{equation}
\begin{split}
r^{2Q}_{\rm dec}=&\frac{1}{3}\Bigg[
\frac{t^{2Q}_g}{T_{1,Q_1}^{\rm eff}}
+\frac{t^{2Q}_g}{T_{1,Q_2}^{\rm eff}}
+\frac{t^{2Q}_s}{T_{1,Q_1}^{\rm idle}}
+\frac{t^{2Q}_s}{T_{1,Q_2}^{\rm idle}} +\left(\frac{t^{2Q}_g}{T_{\phi,Q_1}^{\rm eff}}\right)^2\\
&+\left(\frac{t^{2Q}_g}{T_{\phi,Q_2}^{\rm eff}}\right)^2
+\left(\frac{t^{2Q}_s}{T_{\phi,Q_1}^{\rm idle}}\right)^2
+\left(\frac{t^{2Q}_s}{T_{\phi,Q_2}^{\rm idle}}\right)^2
\Bigg],
\label{eq:rT1_twoqubit}
\end{split}
\end{equation}
where $t^{2Q}_g = 80$~ns is the CP gate duration and $t^{2Q}_s = 10$~ns is the inter-pulse spacing. $T_{1,Q_i}^{\rm eff}$ and $T_{\phi,Q_i}^{\rm eff}$ are the effective energy relaxation  and pure dephasing times during the CP gate. $T_{1,Q_i}^{\rm idle}$ and $T_{\phi,Q_i}^{\rm idle}$ are the energy relaxation  and pure dephasing times during the idling periods.
With the decoherence parameters listed in Table~\ref{tab:coherence_times}, the contributions from decoherence effects for ${\rm CP}(\pi/2)$ and ${\rm CP}(\pi)$ are estimated as $0.16\%$ and $0.19\%$, respectively.

\begin{figure}[t]
\includegraphics[width=\columnwidth]{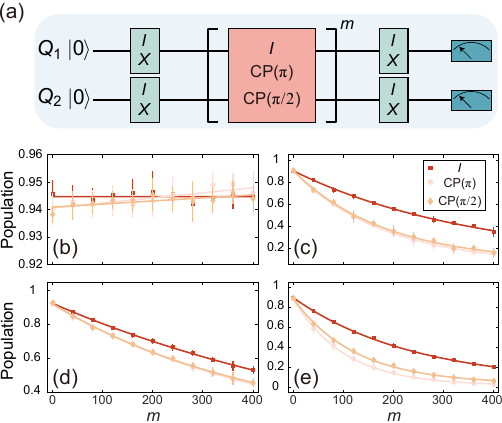}
\caption{ Pulse-induced errors of CP gates.
(a) The sequence for extracting pulse-induced errors of CP gates. $m$ repeated identity, $\mathrm{CP}(\pi)$, or
$\mathrm{CP}(\pi/2)$ gates are applied, with optional $\pi$-pulses
for state preparation and readout mapping.
(b--e) The measured populations (markers) for initial states $|00\rangle$, $|01\rangle$, $|10\rangle$, and $|11\rangle$, respectively. The curves are exponentially fitted (solid lines) except for the $|00\rangle$ case (linear fit).
}
\label{figs4}
\end{figure}

To evaluate the contribution of pulse-induced errors during the CP gate, we characterize
these errors using the sequence shown in Fig.~\ref{figs4}(a).
The experiment is performed on the four computational
basis states $|00\rangle$, $|01\rangle$, $|10\rangle$, and $|11\rangle$, with $m$ repeated identity, CP($\pi/2$) or CP($\pi$) gates. 
The corresponding experimental results are
shown in Figs.~\ref{figs4}(b)--(e). 
For the \(|00\rangle\) initial state, the populations for repeated identity gates are almost constant, while the populations for CP($\pi/2$) and CP($\pi$) gates exhibit slight rising curves. This may be understood as CP pulses facilitating the conversion of residual thermal excited-state populations into the ground state. Then, the pulse-induced transition errors of the $|00\rangle$ state are extracted from the slopes of the three linear fits.
The populations corresponding to the \(|01\rangle\), \(|10\rangle\), and \(|11\rangle\) initial states exhibit
 decay curves and are fitted to
\(P(m)=Ap^m+B\), giving three sets of decay constants $p_{\rm I}$, $p_{\rm CP ({\pi/2})}$, and $p_{\rm CP ({\pi})}$. 
The corresponding error rates are extracted by 
$r_{\rm pulse}=1-{p_{\rm CP}}/{p_{\rm I}}$. 

The extracted $r_{\rm pulse}$ contains both the additional energy
relaxation caused by difference between effective and idling $T_1$ times during gate and other pulse-induced unwanted transitions. After excluding the influence of additional energy relaxation, the contributions to the unwanted-transition errors for the states $\{|00\rangle, |01\rangle, |10\rangle,
|11\rangle\}$
are $\{0.00028,0.044,0.016,0.067\}\%$ for the $\mathrm{CP}(\pi/2)$ gate
and $\{0.00046,0.019,0.012,0.084\}\%$
for the $\mathrm{CP}(\pi)$ gate, respectively. The unwanted-transition errors are estimated
to be   \(0.13(3)\%\) for the
CP($\pi/2$) gate and \(r_{\rm unw}=0.12(3)\%\) for the CP($\pi$) gate.  {As listed in Table~\ref{tab:gate_errors},} we find that the CP gate errors measured in our experiments agree well with the contributions from decoherence effects and pulse-induced errors.

\subsection{Single-qutrit gate errors}
\label{sec:qutrit_cirb_error}

Single-qutrit gate infidelity mainly originates from decoherence effects. Unlike the single-qubit case, dephasing makes a substantial
contribution to single-qutrit gate infidelity. Therefore, the dominant error sources for single-qutrit gates include energy relaxation and dephasing. These contributions can be evaluated via~\cite{Morvan2021}
\begin{equation}
e_{\rm dec}^{\rm qutrit}
\simeq
\frac{t^{\rm qutrit}_g}{12}\left(2\Gamma_{01}+2\Gamma_{12}+2\Gamma_{02}
+\Gamma_{1}+\Gamma_{2}
\right).
\label{eq:qutrit_process_infidelity}
\end{equation}
Where $t^{\rm qutrit}_g$ is the single-qutrit gate duration.
$\Gamma_{01} = {1}/{T_{2}^{(01)}}$, $\Gamma_{12} = {1}/{T_{2}^{(12)}}$, and $\Gamma_{02} = {1}/{T_{2}^{(02)}}$ are dephasing rates in the $|0\rangle/|1\rangle$, $|1\rangle/|2\rangle$, and $|0\rangle/|2\rangle$ subspaces, respectively. $\Gamma_{1} = {1}/{T_{1}^{(10)}}$ and $\Gamma_{2} = {1}/{T_{1}^{(21)}}$ are decay rates of decay processes  $|1\rangle\rightarrow|0\rangle$ and $|2\rangle\rightarrow|1\rangle$, respectively. {The gate durations for $H$ and $\Sigma_x(\pi/4)$
are 150 ns and 50 ns, respectively.} {With the decoherence parameters listed in Table~\ref{tab:coherence_times}, the contributions from decoherence effects for $H$ and $\Sigma_x(\pi/4)$ are estimated as $0.33\%$ and $0.11\%$, which show good agreement with experimentally measured results of $0.34(4)\%$ and $0.12(2)\%$.
 }



%